\documentclass[conference]{IEEEtran}

\usepackage{amsmath,amssymb}

\usepackage{booktabs}
\usepackage{tabularx}
\usepackage{multirow}
\usepackage{array}

\usepackage{graphicx}
\usepackage{xcolor}

\usepackage[caption=false,font=footnotesize]{subfig}
\usepackage{microtype}
\usepackage{todonotes}
\usepackage{hyperref}
\usepackage{balance}

\newcommand{\nnz}{\operatorname{nnz}}

\title{From Unstructured Sparsity to Structured Execution for Sparse-Dense Matrix Multiplication on CPUs}

\author{
Habib Aouinti, Nesrine Sfar, Léo Pradels, Olivier Sentieys\\
University of Rennes, Inria, IRISA, Rennes, France \vspace{-1em}
}
\begin{document}
\bstctlcite{BSTcontrol}
\maketitle
\begin{abstract}
General-purpose Sparse-dense Matrix Multiplication, or SpMM, is a fundamental kernel in scientific computing and deep learning. We propose BRIK, a tuning-free approach for SpMM on CPUs. BRIK uses the Hierarchical Bitmap Indexed Tiles, or HiBIT, format to expose local sparsity structure and transform irregular sparse data into structured SIMD execution. It reorganizes the sparse matrix into two
complementary execution views that favor either output reuse or dense-input
reuse. 
Rather than executing both kernels and selecting the fastest, BRIK analytically estimates which reuse strategy is expected to perform better from the matrix structure, data-movement estimates, and hardware characteristics. It retains only the selected execution view. BRIK further adapts execution by selecting the available SIMD implementation and effective thread count without auto-tuning or search-space exploration. We evaluate BRIK across diverse sparse workloads and multiple CPUs. HiBIT achieves the highest compression among all evaluated formats across the sparsity range, while BRIK achieves speedups of 1.45 to 5.53 times over the evaluated baselines.
Its analytical selector chooses the faster execution view in 85.52 percent of
cases. These results show that BRIK converts irregular sparsity into efficient
structured CPU execution without trial-based tuning.
\end{abstract}

\section{Introduction}

Sparse-dense matrix multiplication (SpMM) is widely used in deep-learning inference with pruned neural networks, including convolutional and transformer-based models. Weight pruning reduces storage requirements and arithmetic operations, but these reductions do not necessarily translate into faster execution~\cite{flashllm}. Irregular memory accesses, data movement, SIMD utilization, and load balancing across parallel workers remain important performance factors~\cite{nmsparse}.

SpMM computes the matrix product $\mathbf{C}=\mathbf{A}\times\mathbf{B}$,
where $\mathbf{A}\in\mathbb{R}^{M\times K}$ contains sparse weights,
$\mathbf{B}\in\mathbb{R}^{K\times N}$ contains dense activations,
and $\mathbf{C}\in\mathbb{R}^{M\times N}$ is the output.
Its arithmetic cost is approximately $2\nnz(\mathbf{A})N$
operations, corresponding to one multiplication and one addition
per nonzero and output column. This operation count does not
capture the cost of processing sparse metadata, accessing
indirect rows of $\mathbf{B}$, and accumulating results into
$\mathbf{C}$. Execution time therefore also depends on matrix
dimensions, sparsity distribution, and memory behavior
~\cite{srt,sparseformatsurvey}. These costs vary with the
sparsity pattern and dense operand dimensions, making it
difficult for a single execution strategy to perform well
across different workloads.

The organization of nonzeros in memory plays an important role
in sparse execution~\cite{survey}. Conventional formats such as
CSR preserve the original matrix ordering, which does not
necessarily match the access and reuse patterns preferred by
modern processors~\cite{sparseformatsurvey,tiledcsr}. Prior work
has addressed these limitations through tiling, blocking,
sorting, and execution-specific packing to improve locality
and SIMD utilization~\cite{SparTA2022,srt}. The appropriate
execution order also depends on which dense operand offers
greater reuse. Grouping sparse contributions by output row
reduces repeated accesses to $\mathbf{C}$, while processing
entries that share a dense-input row allows reuse of
$\mathbf{B}$. These two strategies favor different sparsity
distributions and matrix dimensions.

Existing sparse formats and execution strategies do not
consistently exploit both forms of reuse. General-purpose
libraries such as Intel oneMKL provide SpMM kernels over
conventional formats like CSR but cannot directly exploit
the local patterns of a specialized tiled representation
~\cite{mkl}. Other approaches adapt sparse execution by
searching over formats, schedules, and kernel configurations
~\cite{autosparse,SparseTIR}. Such methods can improve
performance but introduce tuning or compilation costs that
must be amortized over subsequent executions.

BRIK addresses these limitations through a tuning-free
execution strategy. Its HiBIT representation maintains a
persistent serialized format that exposes local sparsity
patterns for constructing two complementary execution views.
An analytical selector chooses the view expected to provide
better data reuse based on matrix structure and hardware
characteristics, without executing or timing candidate kernels.
The paper makes the following contributions:

\begin{itemize}
\item We present HiBIT, a hierarchical bitmap format that exposes
local sparsity patterns to guide SpMM execution while achieving
higher compression than the evaluated sparse formats.
\item Using HiBIT, we construct two execution views that favor
either output reuse or dense-input reuse, retaining only the
selected view.
\item BRIK estimates the data movement of each view and selects
between them without executing candidate kernels.
\item We evaluate BRIK across multiple CPUs, covering compression,
selector accuracy, performance portability, scalability, and
memory traffic.
\end{itemize}

The remainder of the paper is organized as follows.
Section~\ref{sec2} reviews sparse formats, tuning approaches,
and related work. Section~\ref{sec:solution} presents BRIK,
including HiBIT, the two execution views, the zero-trial selector,
and the execution strategy. Section~\ref{sec:experiments}
describes the experimental setup and evaluates compression,
dataflow selection, performance portability, DRAM traffic,
and preparation cost. Section~\ref{sec:conclusion} concludes
the paper.
\section{Background and Related Work} \label{sec2}

\subsection{Sparse Formats and Their Limits}

A CSR row kernel visits the nonzeros of one row in order and, for each
nonzero entry $(k,\mathbf{A}_{ik})$, fetches the corresponding dense row of
$\mathbf{B}$ and accumulates the product into the output row of
$\mathbf{C}$. This dataflow provides exclusive output-row ownership,
avoids synchronization, and maps naturally to row parallelism.
However, indirect accesses to $\mathbf{B}$, repeated updates to
$\mathbf{C}$, and irregular row lengths can limit locality and
parallel efficiency~\cite{JITSPMM}.
Blocked formats such as BSR and CSB group nearby nonzeros to improve
locality and reduce indexing overhead. BSR stores dense blocks, which
can introduce padding for partially occupied regions, while CSB uses
compressed local coordinates within sparse blocks. Hierarchical
bitmap representations instead encode occupancy across multiple
granularities. SMASH uses a configurable bitmap hierarchy with
hardware-assisted indexing, while ZeD employs hierarchical bit-trees
for zero skipping and sparse execution~\cite{smash,zed}.
These representations show that hierarchical metadata can support
both compression and computation. HiBIT follows this principle but
combines coarse-block occupancy with exact fine-tile bitmaps that
expose local row patterns for CPU SpMM. Unlike dense block storage,
HiBIT encodes only occupied positions within each fine tile, avoiding
storage of explicit zeros while preserving their local arrangement.
Its column masks directly identify the output rows sharing
a dense-input row, enabling mask-based reuse without reconstructing
individual nonzero coordinates. These patterns serve as an interface
for constructing two execution views, allowing BRIK to exploit either
output reuse or dense-input reuse rather than following a single
sparse traversal order.

\subsection{Tuning Cost}

Sparse systems often use search or tuning to adapt execution to
the input and hardware. For example, SparseTIR constructs a search
space over sparse formats and scheduling transformations to identify
efficient implementations~\cite{SparseTIR}. Although such tuning
can capture architectural effects that are difficult to model
analytically, its cost grows with the number of candidate
configurations and can be difficult to amortize when matrices change
frequently, operators execute only a limited number of times, or
preparation latency matters.

Recent approaches reduce the need for runtime benchmarking.
DA-SpMM uses input and hardware characteristics to adapt among SpMM strategies, while SEER predicts kernels
using a lightweight decision model~\cite{daspmm,seer}.
BRIK instead performs zero measured trials and requires no trained
performance model. Its execution view, SIMD path, and effective
thread count are derived from HiBIT metadata, matrix dimensions,
and analytical estimates of work and memory traffic.

\subsection{Related Work}

Prior work improves sparse computation through complementary
execution and scheduling strategies. Tensor-algebra compilers such
as TACO generate sparse kernels from user-specified formats and
schedules, while WACO and AutoSparse jointly optimize representations
and execution schedules using workload-aware search or
auto-tuning~\cite{taco,waco,autosparse}.

Other systems focus on improving specific SpMM dataflows.
Rosko reformulates SpMM using row-skipping outer products and
derives tiling parameters from CPU resources and sparsity~\cite{rosko}.
Sparse Register Tiling reorganizes unstructured sparse data through
static tiling and compressed packing to improve register reuse
~\cite{srt}. MaSpMM improves memory locality through cache-aware
tiling and a layout designed to reduce data movement on multicore
CPUs~\cite{MaSpMM}. JITSpMM uses JIT-generated SIMD kernels to
reduce memory traffic and improve load balance~\cite{JITSPMM}.

These methods improve sparse execution through tiling, scheduling,
or specialized kernels, while adaptive approaches select execution
strategies according to workload characteristics. BRIK combines a
persistent hierarchical representation with two complementary
execution views and analytical per-matrix selection, without
benchmarking candidate kernels or using a trained performance model.

\begin{figure*}[t]
\centering
\includegraphics[width=.98\linewidth]{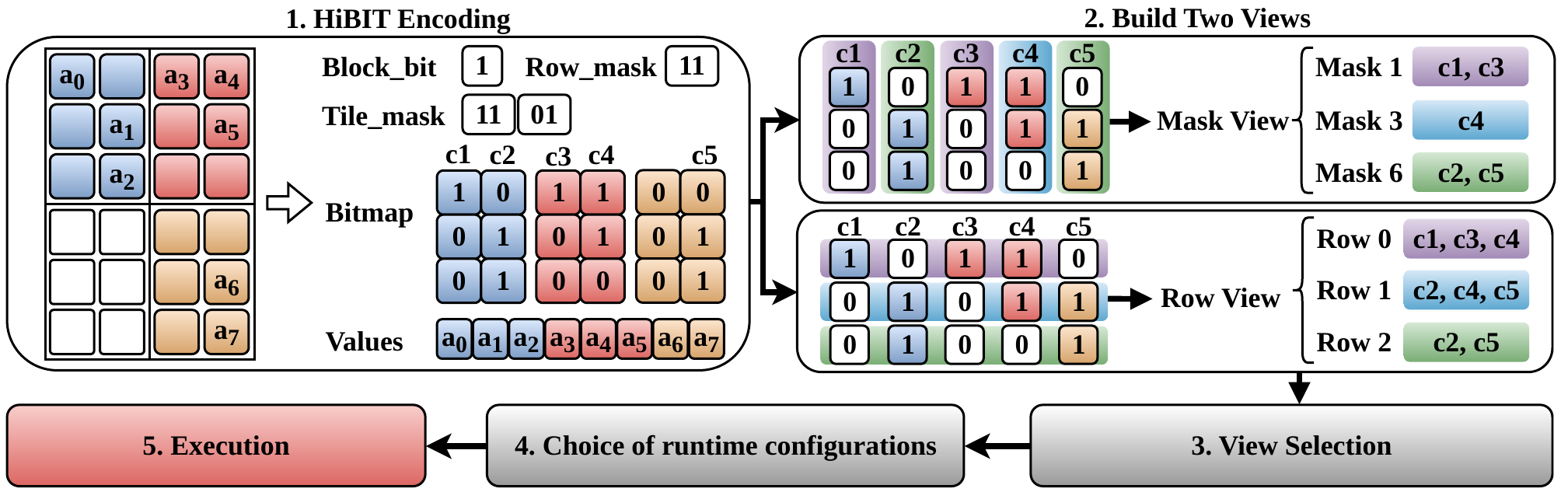}
\caption{BRIK workflow and HiBIT example. A $6\times4$ block is partitioned
into $3\times2$ tiles, encoded as column masks, and reorganized into the
row-owned and mask-cooperative views before zero-trial selection and
execution.}
\label{fig:decision-map}
\end{figure*}
\section{Proposed Solution}\label{sec:solution}

BRIK separates SpMM into a one-time \emph{preparation phase} and a repeated
\emph{execution phase}. Preparation begins by encoding the input sparse matrix into
HiBIT, which exposes the structural information used by the remaining steps.
BRIK then constructs two candidate execution views. An analytical selector
chooses the view expected to perform better for the current matrix and
hardware, after which the unselected view is discarded and SIMD and parallel
execution are configured. 
Execution then operates directly on
the retained layout using independent output tasks. 
Figure~\ref{fig:decision-map} summarizes the BRIK workflow, illustrating how HiBIT encoding exposes column masks that are reorganized into the two views before selection and execution.
\subsection{HiBIT, a Structural View of Sparsity}
\label{sec:hibit}

HiBIT is a hierarchical bitmap format that partitions the sparse matrix into fixed-size coarse blocks. Each coarse block $T_0$ covers $32\times16$ entries of $\mathbf{A}$ and is further divided into an $8\times8$ grid of $4\times2$ fine tiles $T_1$. 
At matrix boundaries, the same tile dimensions are retained and positions outside the matrix are treated as zero. 
Empty blocks and tiles are not stored.

HiBIT describes the sparse structure using four metadata streams: \{\emph{block\_bit}, \emph{row\_mask}, \emph{tile\_mask}, and \emph{bitmap}\}.
The \emph{block\_bit} contains one bit per logical $T_0$ block and identifies active blocks. For each active block, the \emph{row\_mask} identifies which of its eight tile rows contain nonzeros. For every active tile row, the \emph{tile\_mask} identifies its active tile columns. Finally, each active tile uses an eight-bit \emph{bitmap} to encode the exact nonzero positions. Numerical values are stored separately in a contiguous stream following bitmap order. Figure~\ref{fig:decision-map} illustrates the hierarchy and metadata on an example sparse block. 

The tile exposes a small set of local sparsity patterns. Each of its two sparse columns is represented by a four-bit mask. Of the 16 possible masks, we exclude the empty mask, leaving 15 non-empty patterns. Therefore, the executor receives an arbitrarily irregular matrix as a fixed vocabulary of local row patterns. This structure enables specialized kernels to identify participating output rows in advance and avoid computation on structural zeros.
HiBIT therefore serves as both a compact representation and a structural interface for constructing execution views from local sparsity patterns.

\subsection{Two Complementary Execution Views}
\label{sec:views}

Preparation reorganizes the same HiBIT format into two execution views that target different forms of data reuse.

The \emph{row-owned view} groups nonzeros by logical output row into batches. An output region of $\mathbf{C}$ can therefore remain active while several sparse contributions are accumulated before it is stored. Each output row belongs to one owner, providing natural independent parallelism. Work can be distributed using accumulated batch counts so that heavily populated rows do not create unnecessary imbalance. This organization is most attractive when nonzeros are scattered, and opportunities to share rows of $\mathbf{B}$ are limited.
\begin{table}[b]
\centering
\caption{BRIK zero-trial view-selection policy. If the listed mask condition is not satisfied, the row-owned view is selected.}
\label{tab:selector-policy}
\renewcommand{\arraystretch}{1.5}
\setlength{\extrarowheight}{3pt}
\begin{tabular}{lll}
\hline
Tile occupancy & Situation & Mask selected when \\
\hline
\multirow{2}{*}{Low: $\rho_{T_1}\leq\tfrac{1}{2}$}
& \shortstack[l]{$\mathbf{B}$ cache-near:\\$S_B\leq2S_{L2}$}
& \shortstack[l]{narrow output:\\$N\leq64$} \\
\cline{2-3}
& \shortstack[l]{$\mathbf{B}$ larger than cache:\\$S_B>2S_{L2}$}
& \shortstack[l]{strong traffic reduction:\\
$Q_{\mathrm{mask}}\leq\tfrac{2}{3}Q_{\mathrm{row}}$} \\
\hline
\multirow{2}{*}{High: $\rho_{T_1}>\tfrac{1}{2}$}
& \shortstack[l]{$\mathbf{C}$ cache-resident:\\
$S_C\leq\tfrac{1}{2}S_{L2}$}
& \shortstack[l]{mask preferred:\\always} \\
\cline{2-3}
& \shortstack[l]{$\mathbf{C}$ not cache-resident:\\
$S_C>\tfrac{1}{2}S_{L2}$}
& \shortstack[l]{$\mathbf{B}$ also exceeds L2:\\
$S_B>S_{L2}$} \\
\hline
\end{tabular}
\end{table}

The \emph{mask-cooperative view} groups masks into buckets
according to their exact mask. Since all entries within a bucket share the same pattern, the participating output rows are known for the entire bucket. A row of $\mathbf{B}$ can then be loaded once and reused across all output rows selected by that mask. This organization is beneficial when many sparse columns exhibit aligned local patterns.

The two views therefore expose complementary reuse opportunities from a
single HiBIT representation: the row-owned view favors reuse of
$\mathbf{C}$, while the mask-cooperative view favors reuse of
$\mathbf{B}$. 
Step~2 of Figure~\ref{fig:decision-map} illustrates this reorganization on the same sparse entries, showing how BRIK changes only their execution order rather than the values themselves.

\subsection{Zero-Trial Selector}
\label{sec:selector}

BRIK selects between the row-owned and mask-cooperative views without executing or timing either candidate. The row-owned view favors reusing output rows of $\mathbf{C}$, while the mask-cooperative view favors reusing rows of the dense input $\mathbf{B}$. The selector estimates which form of reuse is more beneficial from information already collected during preparation.

Since both views operate on the same dense width $N$ and value size, these common factors are ignored. Their estimated data movement is expressed as
\begin{equation}
Q_{\mathrm{row}}=\nnz(\mathbf{A})+2E_r,
\qquad
Q_{\mathrm{mask}}=E_m+2U.
\end{equation}
For the row-owned view, $\nnz(\mathbf{A})$ estimates accesses to $\mathbf{B}$, since each nonzero requires a contribution from one dense-input row. The term $E_r$ counts row-accumulation regions in $\mathbf{C}$, each loaded before accumulation and stored afterward.
For the mask-cooperative view, $E_m$ counts mask entries, each loading one row of $\mathbf{B}$ for reuse across the output rows selected by its mask. The term $U$ counts the output rows activated by these masks, with each activation requiring a load and store of $\mathbf{C}$.
In the example of Figure~\ref{fig:decision-map}, the mask view contains six entries ($E_m=6$) activating five output rows ($U=5$), while the row-owned view contains three accumulation regions ($E_r=3$). The ratio $Q_{\mathrm{mask}}/Q_{\mathrm{row}}$ compares the estimated data movement of the two views, with smaller values favoring the mask-cooperative view.

Traffic is only one part of the decision. BRIK also considers tile occupancy $\rho_{T_1}$, output width $N$, and the estimated footprints of the dense operands relative to the private L2 cache. 
$\rho_{T_1}$ represents the average fraction of nonzero positions within active tiles, with $0<\rho_{T_1}\leq1$. 
For value size $s_v$, BRIK estimates the dense working sets as
\begin{equation}
S_B=KNs_v,
\qquad
S_C=MNs_v,
\label{eq:selector-footprints}
\end{equation}
where $S_B$ and $S_C$ represent the estimated footprints of
$\mathbf{B}$ and $\mathbf{C}$, respectively. These estimates are
compared with the detected private L2 capacity $S_{L2}$.
Table~\ref{tab:selector-policy} summarizes the complete selection
policy.

When $\rho_{T_1}\leq\tfrac{1}{2}$, a sparse column is less likely
to update several output rows, limiting opportunities for cooperative
input reuse. If $S_B\leq2S_{L2}$, BRIK considers $\mathbf{B}$ to
be in a near-cache regime and selects the mask view only for narrow
outputs ($N\leq64$). The factor of two accounts for possible partial
cache reuse without assuming that the entire operand fits in L2.
The width threshold of 64 provides a fixed, power-of-two boundary
between narrow and wider outputs, approximating the regime in which
mask cooperation remains beneficial. For larger $\mathbf{B}$, input
reuse becomes more important, but the mask view is selected only when
$Q_{\mathrm{mask}}\leq\tfrac{2}{3}Q_{\mathrm{row}}$. This requires
a predicted traffic reduction of at least one-third, providing a
margin for dispatch overhead and irregular memory accesses not
captured by the traffic estimate.

When $\rho_{T_1}>\tfrac{1}{2}$, higher occupancy increases the
likelihood of sharing a loaded row of $\mathbf{B}$ across several
output rows. If $S_C\leq\tfrac{1}{2}S_{L2}$, BRIK selects the mask
view. This conservative capacity threshold leaves room for dense-input
rows and metadata while accounting for cache conflicts. Otherwise,
the decision depends on the estimated footprint of $\mathbf{B}$.
If $S_B>S_{L2}$, the mask view is preferred to reduce dense-input
traffic. If $S_B\leq S_{L2}$, the row-owned view is selected to
limit repeated updates to the larger output.

The thresholds were informed by offline measurements of both
execution views and simplified into fixed, architecture-interpretable
heuristics. They are applied without retuning for individual workloads
or processors, with cache thresholds expressed relative to the
detected L2 capacity. BRIK requires no runtime measurements,
candidate execution, or online fitting. After selection, it
releases the unused execution view.

\subsection{Execution and Portability}

Execution follows the retained view, with parallel tasks assigned
to disjoint output regions. In the row-owned view, each owner
handles one output row, processing sparse contributions in batches
of up to eight entries. The output accumulator remains in registers
across these contributions, reducing repeated loads and stores
of $\mathbf{C}$. In the mask-cooperative view, each owner handles
a group of up to four output rows. Within each group, sparse
entries are organized into buckets according to their exact
four-bit masks. This grouping preserves output ownership while
allowing entries with the same sparsity pattern to share a
specialized execution path. Each of the 15 nonempty masks maps
to a precompiled microkernel that loads a row of $\mathbf{B}$
once and reuses it across the output rows indicated by the mask.
Since the participating rows are known in advance, no per-nonzero
row checks are needed. Dispatch occurs once per nonempty bucket,
outside the inner loop, without runtime code generation.
When the number of owners is insufficient to occupy the available
threads, BRIK partitions the dense-column dimension into
nonoverlapping panels. Each owner-panel task accumulates all
contributions to its assigned output region, so no two tasks
update the same element of $\mathbf{C}$. Execution therefore
requires no atomics, locks, or reductions. The effective thread
count is limited by the number of available tasks. ISA selection
is performed once before execution, using AVX-512 when supported,
otherwise AVX2/FMA, or a scalar implementation. The precompiled
kernels support FP32 and FP64, vectorize along the dense output
dimension, and handle incomplete SIMD vectors with scalar
operations.
\begin{figure*}[t]
\centering

\subfloat[
Compression relative to CSR across all benchmarks. Values above $1$
indicate lower storage than CSR.
\label{fig:compression}
]{%
\includegraphics[width=0.31\textwidth]
{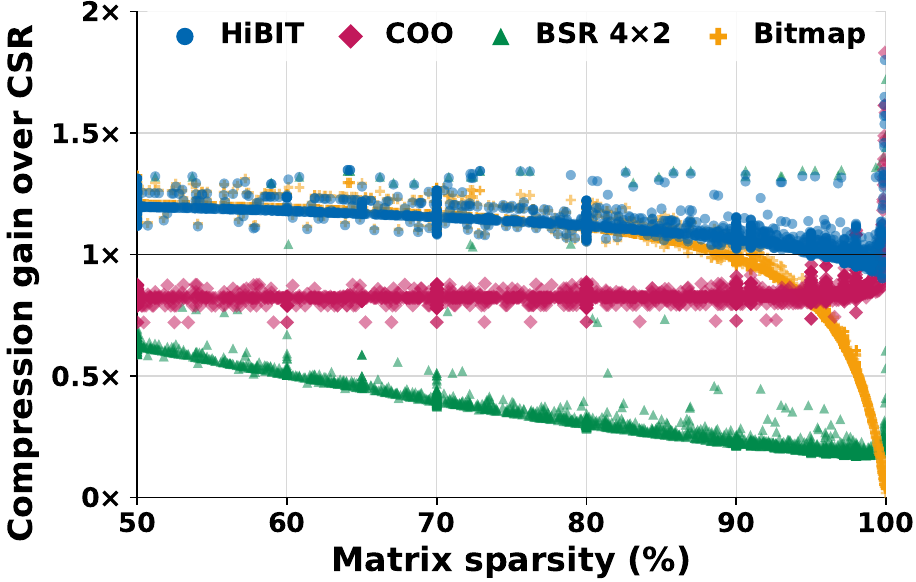}
}
\hfill
\subfloat[
Geometric-mean slowdown of view selection relative to an evaluation-only oracle on four CPUs. Lower is better.
\label{fig:portability-selection}
]{%
\includegraphics[width=0.31\textwidth]
{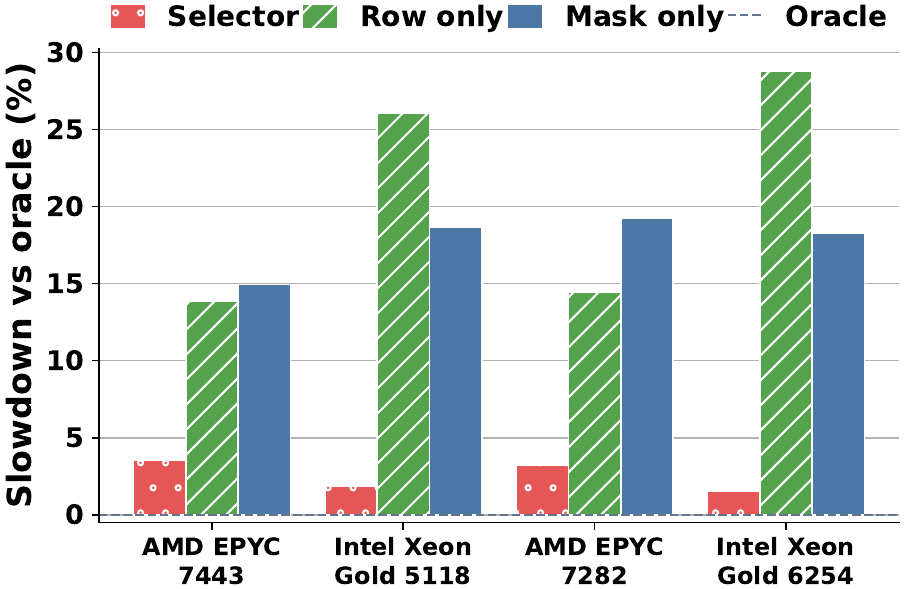}
}
\hfill
\subfloat[
Geometric mean of performance relative to the fastest measured implementation on each CPU. A value of $1$ denotes the best measured performance.
\label{fig:portability}
]{%
\includegraphics[width=0.31\textwidth]
{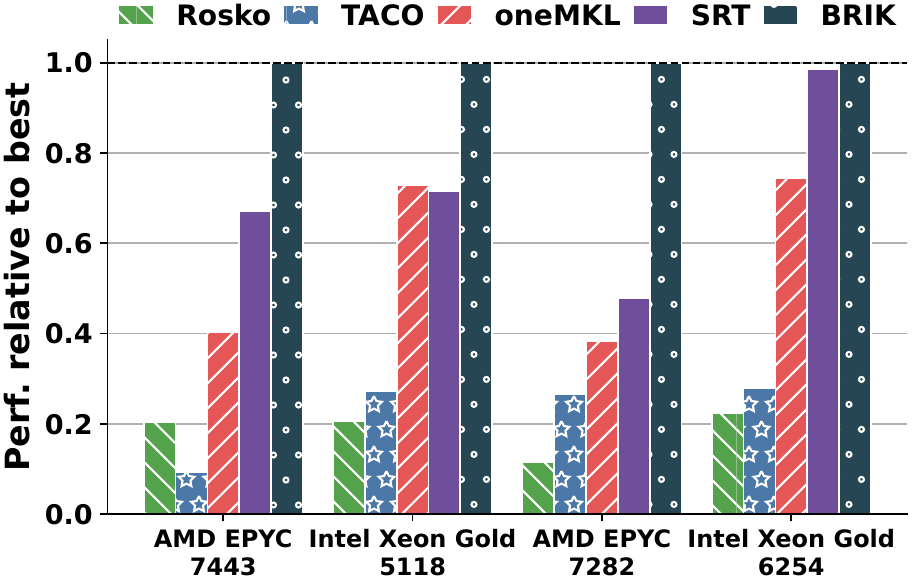}
}
\caption{BRIK storage efficiency and performance portability:
(a) compression relative to CSR,
(b) zero-trial selector slowdown relative to an evaluation-only oracle, and
(c) Performance relative to the fastest measured implementation on each CPU.}
\label{fig:portability-summary}
\end{figure*}

\section{Experimental Setup and Results}
\label{sec:experiments}

\subsection{Platforms}

We evaluate BRIK on four x86 CPU platforms spanning different
processor generations, cache organizations, and SIMD capabilities:
AMD EPYC 7282, AMD EPYC 7443, Intel Xeon Gold 5118, and Intel
Xeon Gold 6254. The AMD processors support 256-bit AVX2, while
the Intel processors support 512-bit AVX-512. Differences in
core count, cache hierarchy, and SIMD capabilities allow us
to evaluate BRIK across several CPU architectures. All nodes
are dual-socket systems without explicit socket-level thread
affinity, allowing the operating system and parallel runtime
to schedule threads across sockets.

Unless stated otherwise, results are reported separately for each
processor and summarized using the geometric mean. All methods
use FP32, identical input matrices, and identical thread budgets.
Baselines use their recommended configurations. We perform five
warm-up iterations followed by twenty measured iterations and
report the median.


\subsection{Workloads and Baselines}

We evaluate BRIK on 4,186 sparse weight matrices from diverse
deep-learning workloads. We include ResNet-18 matrices with tile-wise and hybrid tile-wise plus fine-grained pruning~\cite{guo2020tilewise}, covering both structured and hybrid sparsity. We also use ResNet-50 and Transformer matrices from the DLMC~\cite{dlmc}. Although DLMC is based on older architectures, it remains a staple benchmark for unstructured sparsity solutions because it provides curated and reproducible matrices from real neural-network weights~\cite{surveydlmc}. To extend the evaluation toward more recent models, we also include the decoder-only OPT-125M~\cite{opt} at 70\%, 80\%, and 90\% sparsity~\cite{opt70,opt80,opt90}. Overall, the workload spans CNNs, encoder-style transformers, and decoder-only language models with varied sparsity patterns and matrix dimensions.

We compare BRIK against oneMKL SpMM with CSR~\cite{mkl}, TACO~\cite{taco}, Sparse Register Tiling~\cite{srt}, and Rosko~\cite{rosko}. Each baseline uses its native sparse representation and execution path. 
For oneMKL 2025.3.1, we use \texttt{mkl\_sparse\_s\_mm} with general CSR matrices and row-major dense operands.
BRIK explicitly dispatches between AVX2 and AVX-512, while oneMKL uses its default ISA dispatch.
Other baselines are rebuilt with host-supported SIMD optimizations.
We also considered JITSpMM as a recent baseline. However, it keeps each output row in SIMD registers, limiting large dense widths. The published evaluation uses widths of only 16 and 32~\cite{JITSPMM}.
In our experiments, it failed on workloads with large dense
widths, so we exclude it from the comparisons.

\subsection{Results}
\subsubsection{Compression}
Figure~\ref{fig:compression} shows the compression gain of each format relative to CSR, where values above one indicate lower storage than CSR. 
Across the 50-99\% sparsity range, HiBIT achieves the highest geometric-mean compression in every sparsity interval. Over the full plotted workload, HiBIT reaches a $7.01\times$ compression ratio relative to dense storage, compared with $6.33\times$ for CSR, $5.32\times$ for COO, $1.95\times$ for BSR-$4\times2$, and $5.80\times$ for the global bitmap~\cite{sparseformatsurvey}.

Metadata width also affects compression. CSR compression drops from $6.33\times$ with ideal bit-packed metadata to $5.52\times$ when metadata fields are stored using the smallest hardware-supported integer width. The same effect is observed for COO and BSR, which also rely on explicit index metadata~\cite{sparseformatsurvey}. HiBIT avoids this loss because its structural metadata uses fixed-width masks and bitmaps.

\subsubsection{Dataflow Selection}

We evaluate the selector by measuring the row-owned and
mask-cooperative views separately and comparing BRIK's choice
with an evaluation-only oracle. The selector follows the
cache-, occupancy-, output-width-, and traffic-based policy
described in Section~\ref{sec:selector}, without timing either
candidate during normal execution. For each layer $\ell$,
the slowdown of method $x$ relative to the faster view is
defined as
\begin{equation}
\mathrm{Slowdown}_{x,\ell}
=100\left(
\frac{t_{x,\ell}}
{\min(t_{\mathrm{row},\ell},t_{\mathrm{mask},\ell})}
-1\right)
\label{eq:slow}
\end{equation}
Across all benchmarks and thread configurations, BRIK selects
the faster view in 85.52\% of cases. Most incorrect selections
occur when the two views have similar execution times, limiting
their effect on performance. BRIK is therefore only 2.54\%
slower than the oracle, compared with 20.30\% for always-row
and 17.95\% for always-mask.

Figure~\ref{fig:portability-selection} shows the results across
the four evaluated CPUs. BRIK remains 1.54--3.52\% slower than
the oracle on each processor, while always-row incurs
13.89--27.87\% slowdown and always-mask incurs
14.95--19.26\%. These results indicate that the same analytical
policy performs consistently across processors without runtime
trials or platform-specific retuning.

\subsubsection{Performance Portability and Scalability}
Having established that the selector remains effective across CPUs, we next examine whether this translates into consistently strong overall performance across the same platforms. 
BRIK achieves the highest aggregate performance on all four CPUs, with speedups of $1.45\times$ to $5.53\times$ over the evaluated baselines. 
Figure~\ref{fig:portability} reports performance relative to the
best aggregate method on each processor, normalized to one.
Relative to the closest competitor, it is $1.49\times$ faster on the AMD EPYC 7443, $1.37\times$ on the Intel Xeon Gold 5118, $2.09\times$ on the AMD EPYC 7282, and $1.01\times$ on the Intel Xeon Gold 6254.  Although the relative ranking of the baselines changes across processors, BRIK remains the strongest overall performer.

\begin{figure*}[t]
\centering
\includegraphics[width=\linewidth]{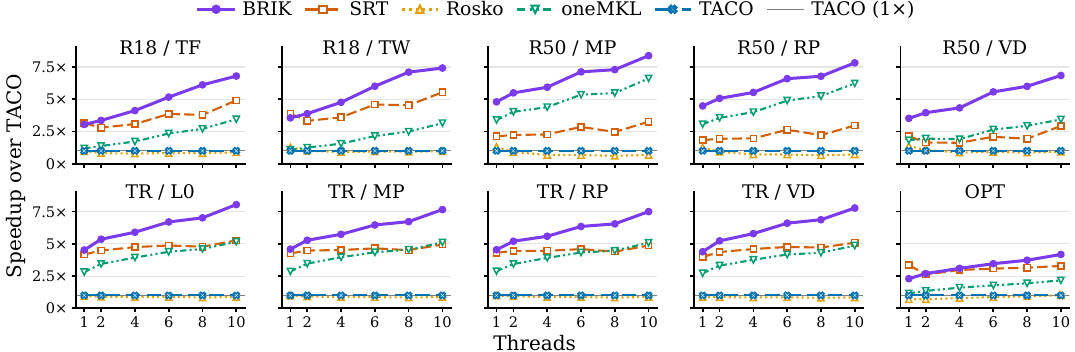}
\caption{Execution speedup over TACO versus thread count across four CPUs. Points are geometrically averaged across sparsity levels and processors after summing layer times per model configuration. Higher is better, and the horizontal line marks TACO ($1\times$). R18, R50, and TR denote ResNet-18, ResNet-50, and Transformer. TF, TW, MP, RP, VD, and L0 denote tile-fine, tile-wise, magnitude, random, variational-dropout, and $L_0$ pruning, respectively.}
\label{fig:thread-scaling}
\end{figure*}

BRIK maintains its performance advantage as the thread count increases.
Figure~\ref{fig:thread-scaling} reports speedup over TACO at the same thread
count across ten model-pruning configurations. BRIK is the fastest method in
57 of the 60 evaluated configurations. The only exceptions occur at one thread, where SRT is slightly faster for
two ResNet-18 configurations and for OPT.
From two threads onward, BRIK provides the best performance in every
configuration. Its geometric-mean speedup over TACO increases from
$3.88\times$ at one thread to $7.13\times$ at ten threads. 
BRIK is on average $1.44\times$ faster than the strongest competing method in each panel. These results show that BRIK's advantage holds across different models, pruning methods, sparsity structures, and thread counts.
\begin{figure}[t]
\centering
\includegraphics[width=\linewidth]{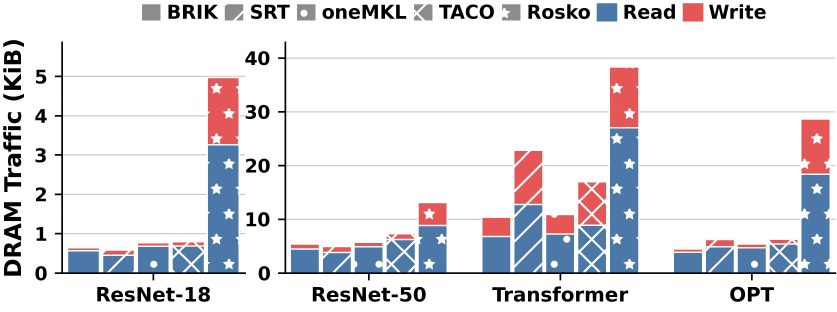}
\caption{DRAM traffic at two threads. Traffic is summed across model layers and geometrically averaged across pruning methods and sparsity levels. Stacked bars separate DRAM reads and writes. Lower is better.}
\label{fig:traffic}
\vspace{-0.2cm}
\end{figure}

\subsubsection{DRAM Traffic}
Since reducing data movement is part of BRIK's view-selection policy, we
also measure its effect on off-chip traffic. Figure~\ref{fig:traffic} reports DRAM reads and writes using two threads. 
For each model, we first sum traffic across all layers for each pruning method and sparsity level, then geometrically average across these configurations.
Read and write traffic are shown separately and stacked to give the total.

The benefit varies by workload: SRT transfers about 9\% less data than BRIK
on ResNet-18 and ResNet-50, while BRIK achieves substantially lower traffic
on DLMC-Transformer and OPT. Overall, BRIK has the lowest geometric-mean DRAM
traffic. Across the four models, BRIK reduces total DRAM traffic by
$1.13\times$, $1.27\times$, $1.41\times$, and $4.61\times$ relative to
oneMKL, SRT, TACO, and Rosko, respectively.
This shows that the solution's traffic-aware choice between the two execution views translates into low off-chip data movement in practice.

\subsubsection{Preparation and Amortization}
We define preparation time as the cost of transforming an input matrix into
an execution-ready state. For BRIK, this includes HiBIT encoding,
construction of both execution views, analytical view selection, and removal
of the unselected view. Each baseline similarly includes its required format
conversion, packing, inspection, and optimization steps.

To cover both SIMD paths, we evaluate one AVX2 processor, the AMD EPYC 7282,
and one AVX-512 processor, the Intel Xeon Gold 5118. Layer times are summed
within each model configuration before geometric averaging across sparsity
levels, pruning methods, thread counts, and processors.

\begin{figure}[t]
\centering
\includegraphics[width=\linewidth]{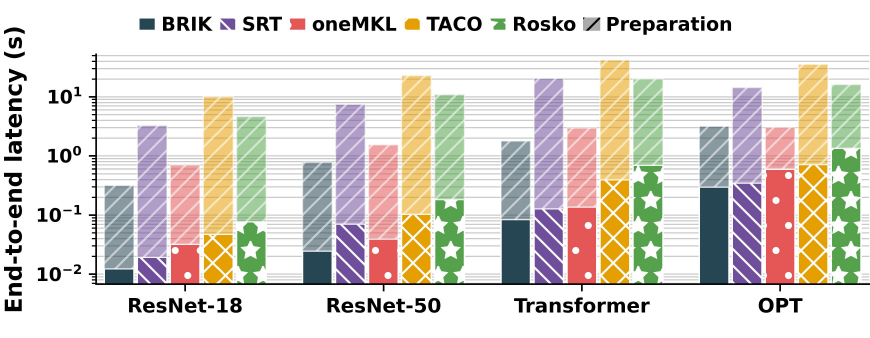}
\caption{End-to-end latency for preparation and one model-wide multiplication,
averaged over the AMD EPYC 7282 and Intel Xeon Gold 5118. Stacked bars separate
preparation and execution costs. Lower is better.}
\label{fig:preparation}
\end{figure}

Figure~\ref{fig:preparation} compares preparation with one model-wide
multiplication. Although preparation dominates the one-shot latency for all
methods, BRIK has the lowest preparation cost across the four
models. Its preparation is $1.57\times$, $8.86\times$, $23.32\times$, and
$10.59\times$ lower than that of oneMKL, SRT, TACO, and Rosko,
respectively. BRIK also provides the fastest execution, outperforming the
next-fastest method, SRT, by $1.68\times$. As a result, even when preparation
is fully included, BRIK has the lowest one-shot latency on aggregate,
achieving a $1.62\times$ speedup over the next-best method, oneMKL.

Preparation is paid once, whereas the execution cost is incurred at every
reuse. Since BRIK already provides the lowest aggregate end-to-end latency at
one multiplication, further reuse strengthens its advantage rather than being
required to recover its preparation cost. 
After 20 multiplications, BRIK saves 1.80~s in total latency compared with the next-best method, oneMKL. 
At this point, preparation accounts for 49.3\% of BRIK's total latency, or approximately 1.05~s. 
Thus, the accumulated latency savings already exceed BRIK's entire one-time preparation cost.
As reuse increases further, the preparation fraction continues to decrease and this advantage grows. 
This shows that BRIK combines inexpensive adaptation with fast execution, allowing its preparation overhead to be amortized quickly.

\section{Conclusion}
\label{sec:conclusion}
We presented BRIK, a tuning-free SpMM approach that organizes
irregular sparsity for structured CPU execution. HiBIT provides
compact storage while exposing local sparsity patterns used to
construct two execution views that favor either output reuse or
dense-input reuse. An analytical selector chooses between these
views without executing candidate kernels. Experiments across
four CPUs show that BRIK maintains its performance advantage
across different workloads and thread counts, reduces DRAM
traffic, and achieves lower end-to-end latency when preparation
costs are included.
Future work will explore sparse-sparse multiplication, GPU
execution, and reductions in preparation cost and temporary
storage. The source code, evaluation scripts, and benchmark
configurations are available at
\url{https://gitlab.inria.fr/haouinti/brik-spmm}.

\newpage
\bibliographystyle{IEEEtran}
\bibliography{BRIK_DATE_compact}
\end{document}